\documentclass[prb,twocolumn,amsmath,amssymb]{revtex4-2}

\usepackage{amsmath}

\usepackage[caption=false]{subfig}
\usepackage{bbm}
\usepackage[utf8x]{inputenc}
\newcommand{\Tr}{\ensuremath{\text{Tr}}}

\usepackage{mathtools}
\usepackage{bbold}
\usepackage{subcaption} 
\usepackage{appendix}
\usepackage{xcolor}
\usepackage{float}
\usepackage{placeins}
\usepackage{braket}
\usepackage{slashed}
\usepackage{graphicx}
\definecolor{darkred}{rgb}{0.4,0.0,0.0}
\definecolor{darkgreen}{rgb}{0.0,0.3,0.0}
\definecolor{darkblue}{rgb}{0.0,0.0,0.7}
\usepackage[bookmarks,linktocpage,colorlinks,
linkcolor = darkred,
urlcolor  = darkgreen,
citecolor = darkblue]{hyperref}
\def\beq{\begin{equation}}
  \def\enq{\end{equation}}
\usepackage{lineno}
\usepackage{comment}
\definecolor{winered}{rgb}{0.8,0,0}
\definecolor{darkb}{rgb}{0,0,0.8}

\usepackage[english]{babel}

\begin{document}

\title{Ergodicity and quantum resources in the compact Abelian Higgs model} 
\author{Zane Ozzello$^{1}$}


\affiliation{$^1$ Department of Physics and Astronomy, The University of Iowa, Iowa City, IA 52242 USA }

\def\lt{\lambda ^t}
\def\note{note}
\def\beq{\begin{equation}}
  \def\enq{\end{equation}}

\date{\today}

\begin{abstract}
Quantum ergodicity and its breaking are properties displayed by quantum many-body systems typically with some type of kinetic constraint.  However, models like the compact Abelian Higgs without kinetic constraints built into their Hamiltonians can still exhibit behavior displaying features aligned with obeying the eigenstate thermalization hypothesis and its violation as the model's coupling parameter is varied.  We track this behavior with a quantity called the probability leakage, which measures how well a state belongs to a designated feature, and use it to observe how eigenstates of parent bond energy values mix in lower coupling limits.  We go on to relate the change in leakage to how well the bipartite entanglement across the spectrum forms the iconic ETH dome-like features.  We then go on to show that the relative lowering of the nonlocal magic, as captured by the antiflatness, measured across the energy spectrum can also be correlated to ergodicity, as does the entanglement and probability leakage.  
\end{abstract}

\maketitle

\section{Introduction}

A primary field of interest in the study of quantum many-body systems is their ability to thermalize.  This behavior is described by the eigenstate thermalization hypothesis (ETH) \cite{Deutsch_eth, Srednicki_eth, Rigol_eth, Deutsch_ethreview}.  The ETH says that an eigenstate of a Hamiltonian can be thought of as a thermal state.  Meaning, local average observables of the eigenstate trend towards their microcanonical average, where the system as a whole acts as a thermal bath for the subsystems.  Systems that obey the ETH are said to be quantum ergodic.  In the classical sense, ergodicity tells us that such a system will explore its entire phase space; however, quantum ergodicity is said to occur when a system obeys the ETH \cite{Serbyn_ethqe}.  

The study of systems and their relationship with the ETH spans the entire research landscape \cite{DAlessio_ethrev, Biroli_thermal, Kawamoto_ethholo, Ho_beyondeth, Sriram_leakage, Miao_ethent, Li_su2eth}.  There is additional research interest in what are referred to as scar states \cite{Ebner_nlmscar, Choi_scar, Hartse_scar, Turner_scar, Feng_scarqml, Moudgalya_scartorus, Surace_scar, Giudici_floquetscar, Serbyn_ethqe, Chen_hsfrydatom, Moudgalya_hsfscarrev}, states with anomalously low entanglement compared to the rest of the spectrum of normally ergodic systems, the existence of such states is considered a sign of weak ergodicity breaking. If we consider ETH obeying systems as fully ergodic, then the other side of the spectrum would be the non-ergodic  Hilbert space fragmented (HSF) systems \cite{Moudgalya_hsfscarrev,Iadecola_symfrag, Yang_hsfconfine, Jeyaretnam_schwing,Budde_hsfgensym, Budde_hsfgs,Ciavarella_hsfkglgt,Sala_hsfdc, Khemani_hss, Morningstar_freezing,Zhou_hsffroze, Steinegger_geofraglgt,Desaules_ergbreak,Hart_isinghss,Yoshinaga_isinghsf,Chen_hsfrydatom}.  HSF systems have their Hilbert space split into dynamically disconnected blocks referred to as Krylov sectors, the span of a given state time-evolved under a given Hamiltonian.  This means that a state from one sector will not be able to evolve over time into another sector regardless of the length of evolution time. 

Historically, the behavior of a system's entanglement between subsystems across its energy spectrum has been a signature of its ergodicity, or lack thereof.  Recently, there has been great interest in a different quantum resource, the nonstabilizerness, or magic.  Magic quantifies how far a state is from a stabilizer state.  According to the Gottesman-Knill theorem \cite{gottesman_theorem}, stabilizer states are efficiently simulable on a classical computer.  However, magic is a basis-dependent quantity, so to measure the magic in a basis independent way, a different quantity is needed.  This is the nonlocal nonstabilizerness, or nonlocal magic, which measures the magic stored in the correlations between subsystems.  With the advent of these quantities, there has been an immense push to benchmark this quantum resource for simulation and to contextualize the phenomena of quantum many-body systems using magic's local and nonlocal forms \cite{Leone_sre, Cao_nlm, Tirrito_nlmflat, Jassera_flatland, Hite_neutrino, Robin_nlmscatt, Ebner_mbtherm, Jha_magicsu21d, Ahmadi_magicscramble, Tarabunga_magincrit, Froland_diffsu2mag, Collura_fermionmag, Chernyshev_neutrino, Grieninger_schwingersb,Sil_rulemagic, Jha_magicsu22d}.  Given these previous studies and the relationship entanglement and nonlocal magic have as measures of quantum complexity, it is natural to try and relate the ergodicity landscape described by the ETH and HSF with the nonlocal magic \cite{Li_nlmtombl, Aditya_nlmspread, Ebner_nlmscar, Odavic_srenonint}. This work follows in these footsteps, but does so by approaching both the relationship of the quantum resources and the approach to ergodicity in models differently from these prior studies.  

Typically, the study of HSF is done with models exhibiting kinetic constraints, rules built directly into a Hamiltonian which restrict state transitions based on properties of neighboring sites.  In this work, we take the compact Abelian Higgs model (CAHM), a  lattice model studied for its confinement properties \cite{Bauer_sb} and do not restrict ourselves to its symmetry sectors, subspaces of the Hamiltonian whose states have the same eigenvalue for a conserved quantity.  Using a model like this allows us to study the ergodic properties of the system as we vary a parameter, in this case the coupling, which is related to the control of string breaking in the model.  To better track the behavior of a model in this way, we use the probability leakage, which tracks how states of the system drift from distinct regions of the Hilbert space as the model changes.  We relate the separation and mixing of these distinct regions to the ergodic regime changes of a model.  Then, taking inspiration from distinct structures in the plotted entanglement spectrum versus energy in ETH studies, we vary a coupling parameter and observe how the nonlocal magic and entanglement change.    

The article is organized as follows.  In Section II, we present the behavior of the CAHM.  We also highlight how we will interpret its eigenstates in terms of their parent eigenspace of the interaction term.  In Section III, we discuss how the model's entanglement across its spectrum changes as the coupling changes and introduce a means of tracking this across coupling changes.  In Section IV, we repeat the procedure of Section III, but with the nonlocal magic and a different way of tracking its behavior with coupling.  In Section V, we discuss how all three of these ways of looking at the ergodicity with changing parameters relate to each other.  Finally, in the appendices, we investigate if subsector behavior arises in our scheme of interpreting a model's Hilbert space.  We also look at our approach to quantum resources for different models and check the ergodic measures for different parameters.  

\section{Model}

Our model of interest is the compact Abelian Higgs model.  The CAHM is a model of scalar electrodynamics, which we work with in one spatial and one temporal dimension \cite{Meurice_cahm}.  There is much recent interest in this model, with studies that implement the model with Rydberg atoms via a mapping to spin-1 sites \cite{Senseman_rydberg} and directly with transmon qutrits \cite{Asaduzzaman_transmon} with the goal of displaying its dynamics on a lattice, such as its properties of string breaking and confinement \cite{Senseman_cahm}.  The CAHM's lattice Hamiltonian is written as 
\begin{align}
\label{eq:cahm}
     H_{CAHM} &= \frac{U}{2}\sum_{i} (L^z_{i})^2 \\ \notag
&+ \frac{Y}{2} {\sum_{i}}   (L^z_{i} - L^z_{i+1})^2-
\frac{X}{\sqrt{2}} \sum_{i} L^x_{i},  
\end{align}
where $L^x\equiv \frac{1}{2}(L^++L^-)$ and $L^z$ are spin operators that act site-wise on a quantum number $m \in [-m_{max}, m_{max}]$.  These operators behave as:  
\begin{align}
    L^z \ket{m} &= m \ket{m}, \quad L^\pm \ket{m} = \ket{m\pm 1}, \\\nonumber
    & \quad L^\pm \ket{\pm m_{max}} = 0.
\end{align}
In particular, we are working with a spin-1 truncation, $m \in [-1,1]$, and unless otherwise stated, we will always be working with the Hamiltonian under open boundary conditions.   

The model features the usual physics of conventional electrodynamics, just with discrete values.  The $m$ quantum number becomes our electric field, thereby making the $U$-term of the Hamiltonian our electric field energy term, putting $U/2$ energy into the system per site.  The $Y$-term gives matter charges interpreted as such via Gauss's law giving the difference between $m$ on different sites.  This term gives an energy of $Y/2$ to the domain walls, which are the places where differences in $m$ values occur on the chain.  The $X$-term is related to the matter currents.  It is the only non-diagonal term in the electric field basis and therefore generates the changes in the chain's configuration.  From a string breaking perspective, the $U$-term creates a linear confining potential between domain walls, the $Y$-term controls the tendency for string breaking, and the $X$-term controls the actual breaking of strings and their motion.  

As a result, the behavior of the system is dictated by the value of $Y$.  When $Y=0$ there is no interaction between sites, with low $Y$ the $X$-term can easily change configurations, at an intermediate $Y$ this behavior is suppressed but still possible, and at the high $Y$ regime the $Y$-term dominates, restricting any changes in the configuration.  In this high-$Y$ limit the possible states are restricted to $Y$-energy manifolds, or $Y$-manifolds $\mathcal{M}_Y$, which are separated by approximately $Y/2$ and their number and value is set by the system size.  Each $Y$-manifold for open boundary conditions is the eigenspace of the Hamiltonian corresponding to 
\begin{equation}
    \label{eq:dy}
    D_Y(s)=\sum_{i}\frac{Y}{2}(m_i-m_{i+1})^2,
\end{equation}
where $m_i$ is the site-wise electric field value and $s=m_0m_1\dots m_{N-1}$ is a site configuration. Each link can contribute values of $0$, $Y/2$, or $2Y$ depending on whether the adjacent sites have values of $m$ that are equal, differ by one, or differ by two, respectively.  

Here is where our procedure differs from other works.  Instead of isolating to symmetry sectors and checking for ergodic behavior within the sector, we use the entire Hilbert space and track the ergodic behavior of the entire system.  In particular, this is done by working over the full spectrum and assigning eigenstates of the full Hamiltonian to their $Y$-manifold by projection and observing how these states from different manifolds intermingle with the change of $Y$.  We follow the mixing of $Y$-manifolds with the leakage probability \cite{Sriram_leakage}.  If we treat the $Y$-term as a parent Hamiltonian, $H_0=\frac{Y}{2} {\sum_{i}}   (L^z_{i} - L^z_{i+1})^2$, this is where we get the $Y$-manifolds. The manifolds are eigenspaces of $H_0$ that share degenerate values according to Equation (\ref{eq:dy}).  The leakage probability gives the weight of the eigenstates of $H_{CAHM}$ that lie outside the manifolds with which they share the most overlap. When $1/Y =0 \text{ }(Y\rightarrow \infty)$ all CAHM eigenstates lie exactly in these parent manifolds, but the gradual increase of $1/Y$ causes these eigenstates to mix across $Y$-manifolds.  Taking the eigenstates of $H_0$ as $\ket{\alpha}$ and the eigenstates of $H_{CAHM}$ as $\ket{\beta}$ then the leakage probability is defined as 
\begin{equation}
    \label{eq:leak}
    \delta_\beta = 1 - \sum_{\alpha \in \mathcal{M}_Y} |\braket{\beta | \alpha}|^2,  
\end{equation}
where $\mathcal{M}_Y$ indicates a $Y$-manifold. We will use 
\begin{equation}
    \label{eq:weight}
    w_\beta=\sum_{\alpha \in \mathcal{M}_Y} |\braket{\beta | \alpha}|^2
\end{equation}
as the weight probability of where these states lie.  In practice, a state is identified with a manifold when its weight is maximal in that manifold as compared to the others.  Then, we can have a projector, $P_Y$, which projects a state into the subspace of specific $Y$-manifolds.  Therefore: 
\begin{equation}
    \label{eq:leak_all}
     \delta_\beta =1 - w_\beta=1 -  \braket{\beta |P_Y| \beta}= 1 - \sum_{\alpha \in \mathcal{M}_Y} |\braket{\beta | \alpha}|^2.
\end{equation}
Specifically, leakage quantifies how well a state of the full Hamiltonian is confined to or spreads across multiple $\mathcal{M}_Y$.  

As a result, using $\delta_\beta$ gives a clear picture of the behavior of the states of the Hamiltonian within and beyond their $Y$-manifolds as the coupling parameter is manipulated.  
\begin{figure}
    \centering
    \includegraphics[width=\linewidth]{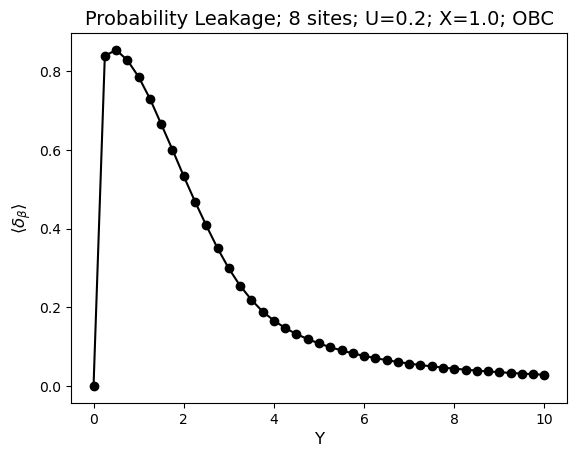}
    \caption{Average probability leakage of the CAHM over all eigenstates under OBC with varied $Y$ and other parameters fixed.  }
    \label{fig:leak}
\end{figure}
This is clearly displayed in Figure \ref{fig:leak} where the average leakage is plotted across the spectrum as the coupling values increase.  At zero coupling, there is no leakage, as the system is disconnected sites.  By the low-coupling regime, the leakage is maximal, indicating that the states are most dispersed outside of their $Y$-manifolds here, mixing amongst one another.  As the $Y$-coupling increases, the leakage decreases showing that the states are better isolating to particular manifolds until reaching the high-$Y$ regime where there is functionally no leakage and the states are completely disparate from one another.  

The behavior of the probability leakage is crucial to understanding the description of ergodicity in the system.  The phenomenon of HSF is measurable by treating the Hamiltonian as an adjacency matrix of a graph and finding the disconnected Krylov sectors within the Hilbert space.  Despite behaving under certain $Y$-regimes as a system under HSF, $H_{CAHM}$ is a completely connected Krylov sector.  However, by varying the coupling, this behavior can be replicated with the mixing and separation of the $Y$-manifolds.  Although a state of the full Hamiltonian could technically reach any part of the Hilbert space, increasing $Y$ can strongly disfavor this, and a large $Y$ functionally restricts a state to a $\mathcal{M}_Y$.  The structure of the CAHM's Hilbert space is further discussed in Appendix \ref{app:man_hsf}.  

\section{Ergodicity and Entanglement}
\label{sec:ent}

\begin{figure*}[t!]
    \includegraphics[width=\textwidth]{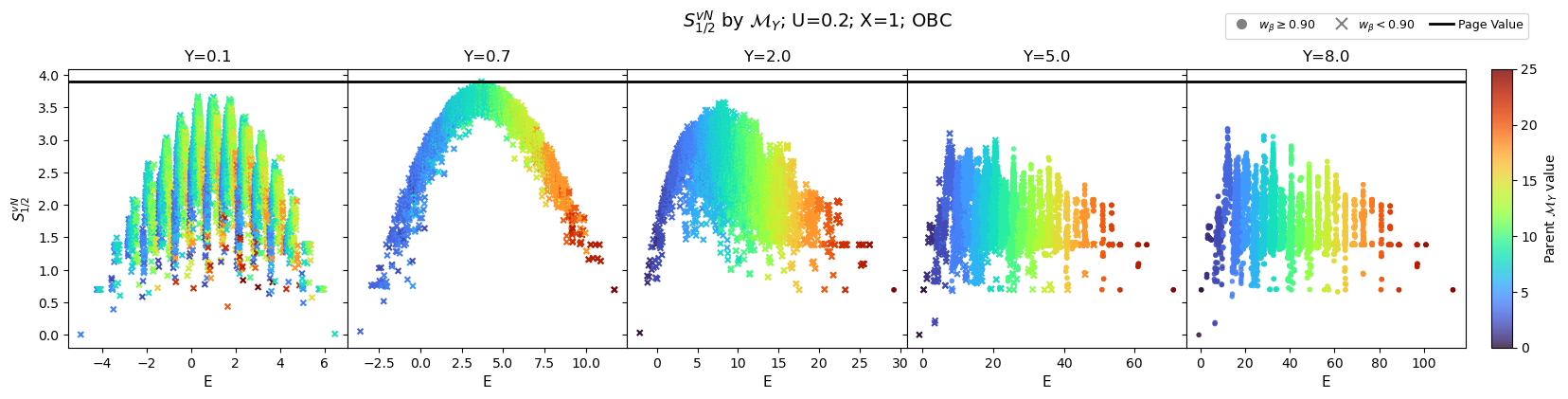}
    \caption{Entanglement versus energy across full Hilbert space for increasing $Y$ with Page value included.  Each plot is color coded according to color bar so that a states original $Y$-manifold is apparent.  Points that are an $\times$ indicate that their weight is less than .90 within a manifold, whereas a state represented with a $\bullet$ has its weight in a manifold of over .90.}
    \label{fig:ent_panels}
\end{figure*}

The behavior of entanglement across the eigenspectrum is a hallmark indicator of ergodic behavior.  Given a system bipartitioned evenly, the von Neumann bipartite entanglement entropy is 
\begin{equation}
    \label{eq:bip_svn}
    S^{vN}_{1/2} \equiv -\Tr(\rho_{A}\ln{(\rho_{A})}),
\end{equation}  
where $\rho_A$ is the reduced density matrix ($\rho_A=\Tr_{B}\rho_{AB}$) of the bipartition, region $A$.  When plotting the bipartite entanglement entropy versus the energy spectrum, a dome-like feature will arise.  The ETH implies this behavior, where the entanglement of an eigenstate is a smooth function of the energy.  The low and high ends of the spectrum will have low entanglement, whereas in the center of the spectrum the entanglement will be maximal.  This curve approaches the Page value \cite{Page_value}, the average entanglement entropy of a subsystem when the full system is in a random pure state.  Given a bipartite system with subsystem $A$($B$) having dimension $d_A$($d_B$) then the Page value is found using \cite{Page_value,Bianchi_page}
\begin{align}
    \label{eq:page}
    \langle S_{A}\rangle &= \sum_{k=d_B+1}^{d_Ad_B} \frac{1}{k} - \frac{d_A-1}{2d_B} \\ \notag
    &= \Psi(d_A d_B + 1) - \Psi(d_B + 1) - \frac{d_A - 1}{2 d_B} 
\end{align}
where $\Psi$ is the digamma function.

However, as a system becomes non-ergodic, the dome-like pattern is lost, and the entanglement across the spectrum lowers away from the Page value.  Instead of a smooth relationship, multiple states at the same energy will have a wide range of bipartite entanglement values as the internal structure of the system disconnects.  
This is manifest in Figure \ref{fig:ent_panels}.  At low coupling, all of the $Y$-manifold values are mixed.  This is apparent both visually and by seeing that they have low weight values, meaning that the eigenstates are not firmly residing in a given manifold.  We clearly see the dome behavior at $Y=0.7$.  There is a narrow band of values, the band rises to the Page value, and the manifolds are mixed; the system appears ergodic.  As coupling increases, the independent manifolds become clear, the band structure dissipates dropping below the Page value, and the weights reduce. Together, all indicating a non-ergodicity of the system and states isolation to $\mathcal{M}_Y$.

These are mostly visual cues; to really track the ergodicity trends with $Y$, we need a means to quantify these visuals.  In ergodic systems the entanglement band will approach the Page value, and when non-ergodic the distance between the maximum entanglement and the Page value increases.  We will measure this by taking the ninetieth percentile entanglement value of the spectrum and finding its difference with the Page value:
\begin{equation}
    \label{eq:sdiff}
    S^{vN}_{diff}= (\langle S_A \rangle-S_{90})/\langle S_A \rangle.
\end{equation}
We take the ninetieth percentile value to avoid picking an outlier, but still keeping track of where the bulk of the dome trends towards the Page value.  

\begin{figure}
    \centering
    \includegraphics[width=\linewidth]{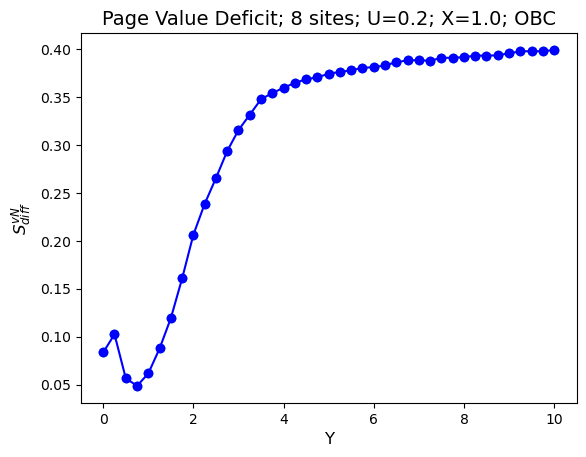}
    \caption{Entanglement deficit from the Page value at the ninetieth percentile at fixed parameters and varied coupling.}
    \label{fig:s90diff}
\end{figure}

\begin{figure*}[t!]
    \includegraphics[width=\textwidth]{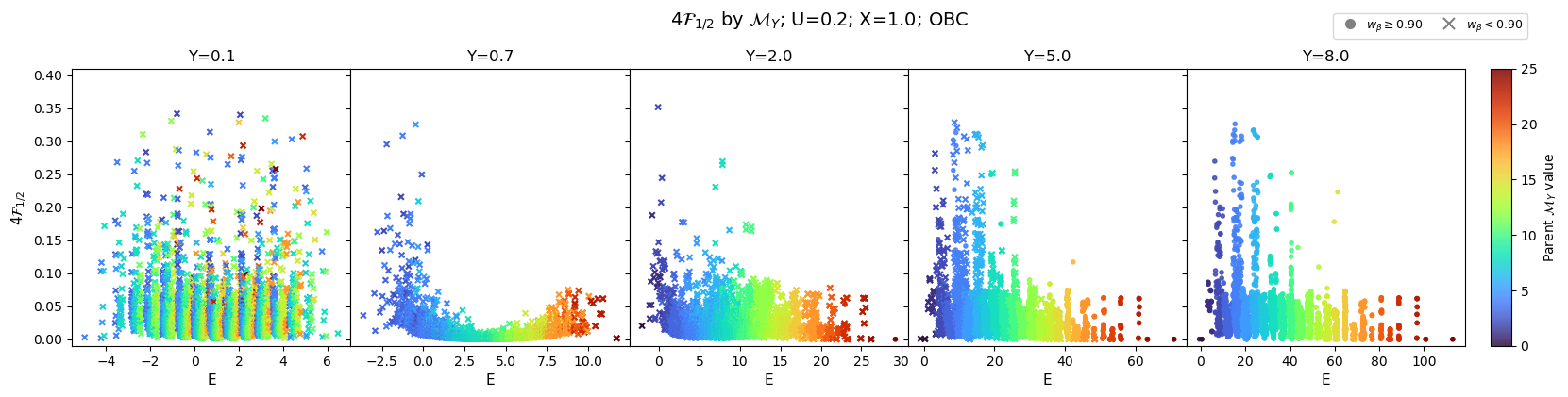}
    \caption{Antiflatness versus energy across full Hilbert space for increasing $Y$ with Page value included.  Each plot is color coded according to color bar so that a states original $Y$-manifold is apparent.  Points that are an $\times$ indicate that their weight is less than .90 within a manifold, whereas a state represented with a $\bullet$ has its weight in a manifold of over .90.}
    \label{fig:antiflat_panels}
\end{figure*}

Figure \ref{fig:s90diff} shows how this value changes with $Y$.  It matches the behavior of Figure \ref{fig:ent_panels}.  There is a jump from zero coupling to a minimal difference where $Y\in[0.5,1.0]$ and the entanglement against the energy is most dome-like. From there, the difference grows larger with the coupling.  This trend combined with the clear behavior of the entanglement figures shows that the system moves with the coupling from an ergodic to non-ergodic regime.

\section{Ergodicity and Nonlocal Magic}

The nonlocal magic \cite{Tirrito_nlmflat, Cao_nlm} between a state partitioned between $A$ and $B$ is generally defined as 
\begin{equation}
    \label{eq:nlm_gen}
        M_n^{(\mathrm{NL})}(\ket{\Psi}) = \min_{U_A \otimes U_B} M_n(U_A \otimes U_B \ket{\Psi}),
\end{equation}
where $M_n$ is a measure of magic called the $n$-stabilizer R\'enyi entropy \cite{Leone_sre}, $\Psi$ is a state, and $U_R$ are unitary matrices that act exclusively on subsystem $R$.  The minimization over $U_A \otimes U_B$ is what removes the dependence on the basis.  

Parallel to there being multiple measures of entanglement that are not generally directly comparable.  To avoid always minimizing over all local operations, there are multiple proven measures of the nonlocal magic.  One such quantity, proven to be a lower bound, is the antiflatness of the entanglement spectrum,
\begin{equation}
    \label{eq:entiflat}
    \mathcal{F}_A(\ket{\psi}) = \langle \rho_A^2 \rangle - \langle \rho_A \rangle^2 = \mathrm{Tr}(\rho_A^3) - (\mathrm{Tr}\rho_A^2)^2,
\end{equation}
which is also the variance of the reduced density matrix.  In this work, to mirror what was done with bipartite entanglement, we exclusively work with bipartite antiflatness of the half-system, which we denote $\mathcal{F}_{1/2}$.  Previous works \cite{Robin_nlmscatt, Hite_neutrino} have used $4\mathcal{F}$ as a saturated lower bound to the nonlocal magic, which we will also repeat with $4\mathcal{F}_{1/2}$.

As with entanglement, nonlocal magic measures correlations across a partitioned system and is dependent on the reduced density matrix of a state.  We endeavor to see if the antiflatness across the energy spectrum yields a similar behavior to that of the entanglement in Section \ref{sec:ent}.  

In Figure \ref{fig:antiflat_panels} we repeat the procedure performed in Figure \ref{fig:ent_panels}.  Much like with the entanglement, some approximate statements can be made about the behavior.  In the very low-coupling regime, all $\mathcal{M}_Y$ are heavily mixed and there is a wide range of antiflatness values as the system is just outside the zero coupling regime.  Then with $Y\in[0.5,1.0]$ the nonlocal magic is comparatively low to the other $Y$ values, and the states are mixed between the manifolds both visually and indicated by their $w_\beta$ still low, as before.  As coupling increases, the antiflatness increases in value across the spectrum, the weights increase in value, and the states mix progressively less.  This trend continues to the high-$Y$ regime where, like with entanglement, the states are again restricted to their manifolds.  The conclusion is this:  Nonlocal magic, when plotted against energy across the spectrum, decreases in value as a system becomes ergodic.  We highlight this behavior outside the CAHM in Appendix \ref{app:other_model}.

\begin{figure}
    \centering
    \includegraphics[width=\linewidth]{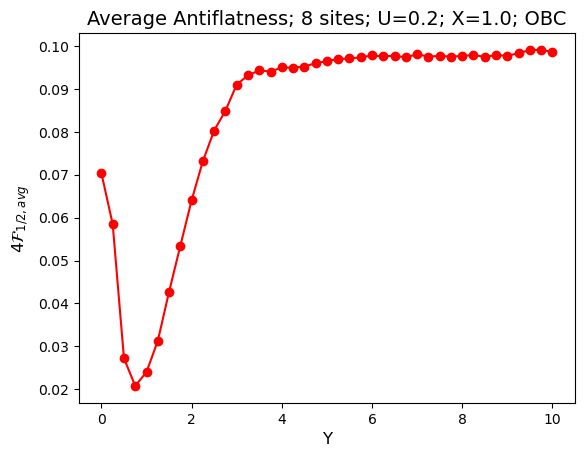}
    \caption{Average antiflatness value across the entire spectrum at fixed parameters and varied coupling.}
    \label{fig:avg_antiflat}
\end{figure}

Again, we want a diagnostic to quantify the visual cue of the changing nonlocal magic across the spectrum.  This is done simply by taking the average over all antiflatness values at each $Y$, $\mathcal{F}_{1/2, avg}$.  We show this value against $Y$ in Figure \ref{fig:avg_antiflat}.  The same behavior that is seen in Figure \ref{fig:s90diff} and visually in Figure \ref{fig:antiflat_panels} occurs here.  We see that the average antiflatness falls in the low-$Y$ regime where the entanglement deficit was minimal and was associated with where the system is ergodic.  
\begin{figure}[h!]
    \centering
    \includegraphics[width=\linewidth]{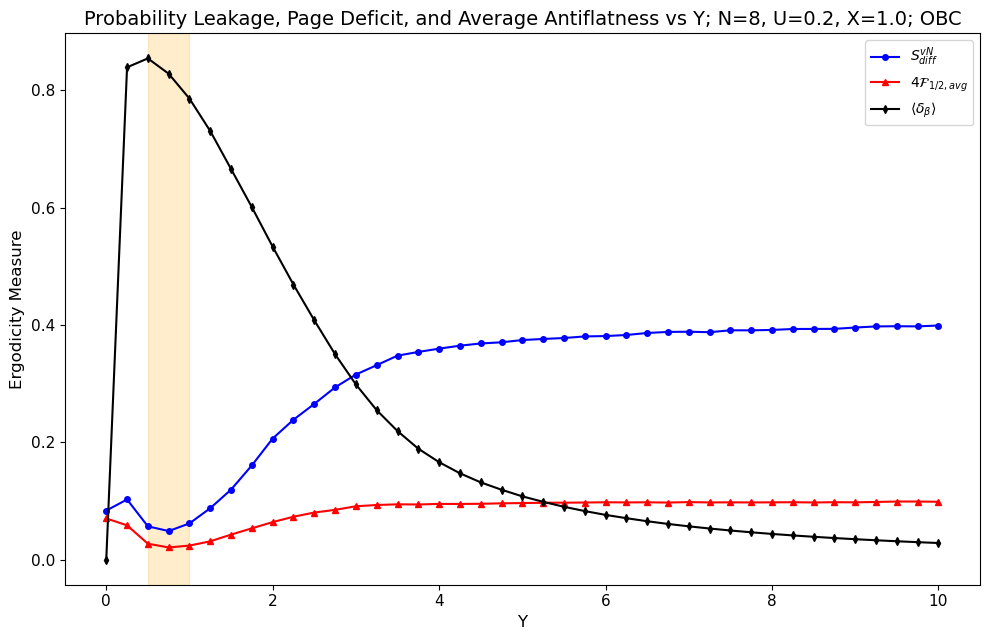}
    \includegraphics[width=\linewidth]{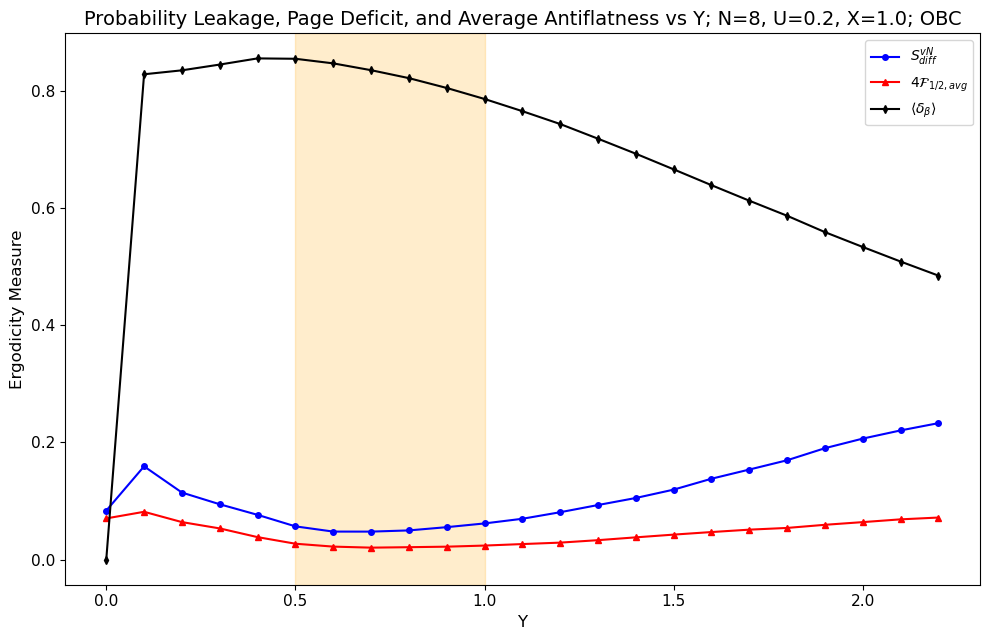}
    \caption{Comparison of probability leakage, Page value deficit, and average antiflatness as $Y$ is increased.  Bottom figure provides a zoomed in view of the $Y=[0.0,2.2]$ range in the top plot.  Highlighted is the region around where behavior seems to be ergodic. }
    \label{fig:all_measures}
\end{figure}

\section{Discussion}
Throughout this work, we have looked at three different quantities to describe the behavior of the CAHM as its $Y$ parameter is varied: probability leakage, the entanglement dome's deficit with the Page value, and the average antiflatness. These quantities appear to capture the same behavior in the model. 
We compare them directly in Figure \ref{fig:all_measures}.  In these plots, it is apparent that all three have roughly correlated behavior.  We see that $S^{vN}_{diff}$ and $\mathcal{F}_{1/2, avg}$ are approximately minimized in the same region.  Additionally, these minima correspond to what is roughly the maximal region in the probability leakage.  Having these behaviors in unison supports our statements before:  knowing that the probability leakage corresponds to the mixing of $\mathcal{M}_Y$ eigenstates with coupling change, this explains the dome-like band arising in the entanglement, and the trends of both these quantities match that of the nonlocal magic.  Therefore, we can use the behavior of nonlocal magic across the energy spectrum, as with entanglement, to make comments on the ergodic behavior of a system.   

\section{Conclusions}
We have demonstrated that the compact Abelian Higgs model displays features of quantum ergodicity. This was shown using $Y$-manifolds from the high-coupling limit and observing their mixing with varied coupling and using the probability leakage.  We demonstrated that this behavior matches the signatures in bipartite entanglement plots over the entire energy spectrum.  Using this as a reference point, we extended the analysis to the antiflatness as a measure of nonlocal magic.  Using this quantity, we demonstrated that across the energy spectrum the nonlocal magic value reduces with ergodicity. This Hamiltonian has also been shown to display confining features, which is also related to the coupling.  The alternate, ergodic perspective for looking at this model offers a new means of describing the behavior of the model in junction with its confinement and string breaking properties.  Future work will focus on cementing these connections along with a more rigorous prescription for describing models with this coupling reliant behavior that the CAHM displays.

\section*{Acknowledgments}
This research was supported in part by the Dept. of Energy under Award Number DE-SC0019139, DE-SC0010113, and DE-SC0026494.  We acknowledge support from the URA Visiting Scholars Program. We thank B. Senseman, M. Hite, Y. Meurice, and S. Mrenna for valuable discussions.  This work benefited from the workshop “From String Dynamics to Event Generation with
Quantum Simulation” (April 2026), which was supported
by U.S. Department of Energy, Office of Science, Office
of Nuclear Physics, InQubator for Quantum Simulation
(IQuS) under Award Number DE-SC0020970 via the program on Quantum Horizons: QIS Research and Innovation for Nuclear Science.

\FloatBarrier

%

\clearpage

\begin{appendix}

\section{Intra-Manifold Fragmentation}
\label{app:man_hsf}

In other studies, the model of interest is often decomposed into its symmetry sectors and then tested for Hilbert space fragmentation by treating the Hamiltonian as an adjacency matrix of a graph and finding disconnected Krylov sectors within these sectors.  As we previously discussed, the CAHM is fully connected.  However, we can treat the $Y$-manifolds like the symmetry subsectors;  both the $Y$-manifolds and symmetry subsectors are subspaces of the model Hamiltonian with states of a shared eigenvalue.  Then we can test for HSF by looking at the projective spaces from these manifolds.  

\begin{figure}
    \centering
    \includegraphics[width=\linewidth]{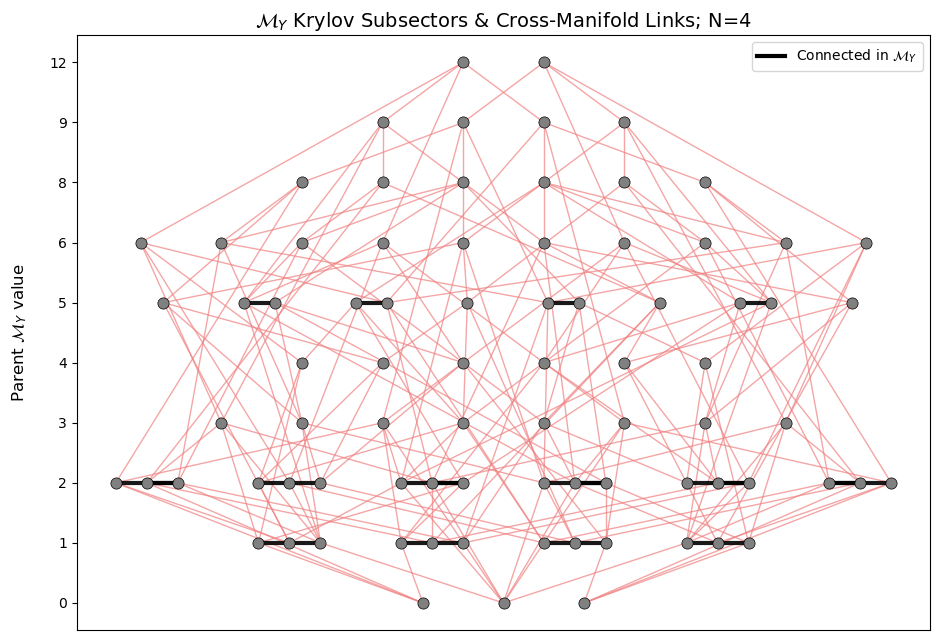}
    \caption{Hilbert space connectivity graph separated by $Y$-manifolds for 4 sites (selected size for visual clarity). }
    \label{fig:n4graph}
\end{figure}

This is what was done in Figure \ref{fig:n4graph}.  On the $y$ axis are the parent $\mathcal{M}_Y$ values.  So each node at those ticks are a state of the full space that projects into that manifold.  Red lines connect states that are reachable from one another and the solid black lines also represent this, but specifically states that share a Krylov subsector, which is not the case for the red connections.  This graph shows the disconnected subsectors per $Y$-manifold, and the additional connections they may have within.  This also highlights a discussion in the main text of how every manifold is connected to one another, as shown with the red lines.  Regardless of choice in nonzero $Y$ value, this graph will look the same.  This is because the connectivity is independent of Y and the $y$-axis values come from the squared portion of Eq. (\ref{eq:dy}), ignoring the coefficient.  

\section{Other Models}
\label{app:other_model}

\begin{figure}
    \centering
    \includegraphics[width=\linewidth]{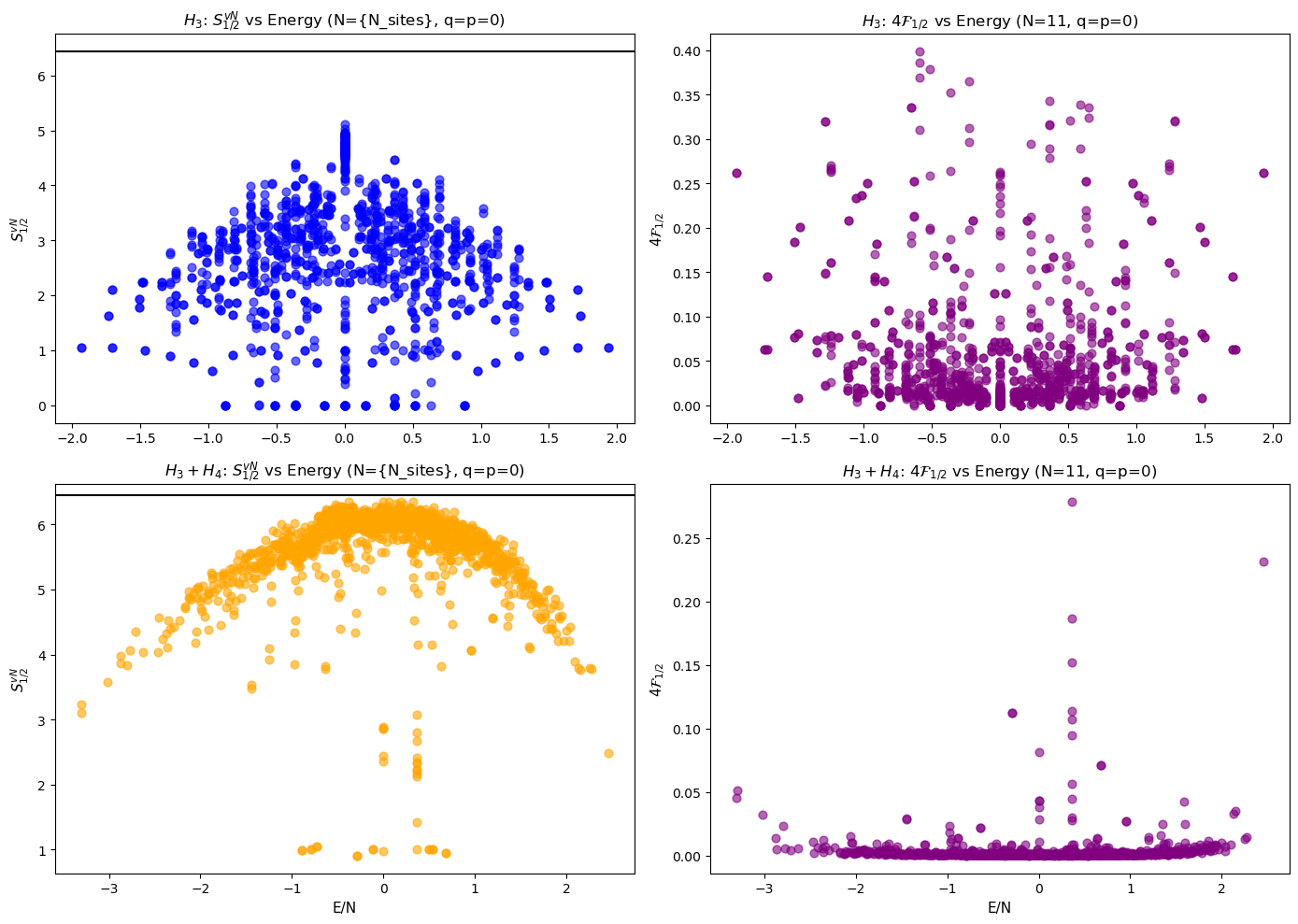}
    \caption{Top are the $H_3$ implemented only, and the bottom adds in $H_4$.  The left are the bipartite entanglement entropy and the right is the half-system antiflatness. Black horizontal line is the symmetry sector resolved Page value.  All found within the dipole and charge equal to zero sector and $x$-axis in energy/sites, all to match conventions in \cite{Sala_hsfdc}.}
    \label{fig:h3h4}
\end{figure}

Here, we demonstrate that the lowering of the nonlocal magic value is a diagnostic of ergodicity with different models.  In \cite{Sala_hsfdc}, two spin-1 Hamiltonians are introduced,     
    \begin{equation}
        H_3 = -\sum_n \left[ S_n^+ \left(S_{n+1}^-\right)^2 S_{n+2}^+ + \mathrm{H.c.} \right]
    \end{equation}
and
    \begin{equation}
        H_4 = -\sum_n \left[ S_n^+ S_{n+1}^- S_{n+2}^- S_{n+3}^+ + \mathrm{H.c.} \right].  
    \end{equation}
These Hamiltonians are split into symmetry sectors.  In their work they go on to show that when taking $H_3 + H_4$ the bipartite entanglement plot yields an ETH like dome, whereas $H_3$ alone does not.  Here, in Figure \ref{fig:h3h4}, we reproduce those entanglement results within the same sector (charge and dipole moment both equal to 0) and repeat for the antiflatness.  Again, we see that the addition of the $H_4$ Hamiltonian, which moves the system into ergodic behavior, causes the reduction in the nonlocal magic as measured by the antiflatness.  

\section{Other Parameter Ranges of the CAHM}
\label{app:other_params}

\begin{figure*}[b]
    \centering
    \includegraphics[width=\linewidth]{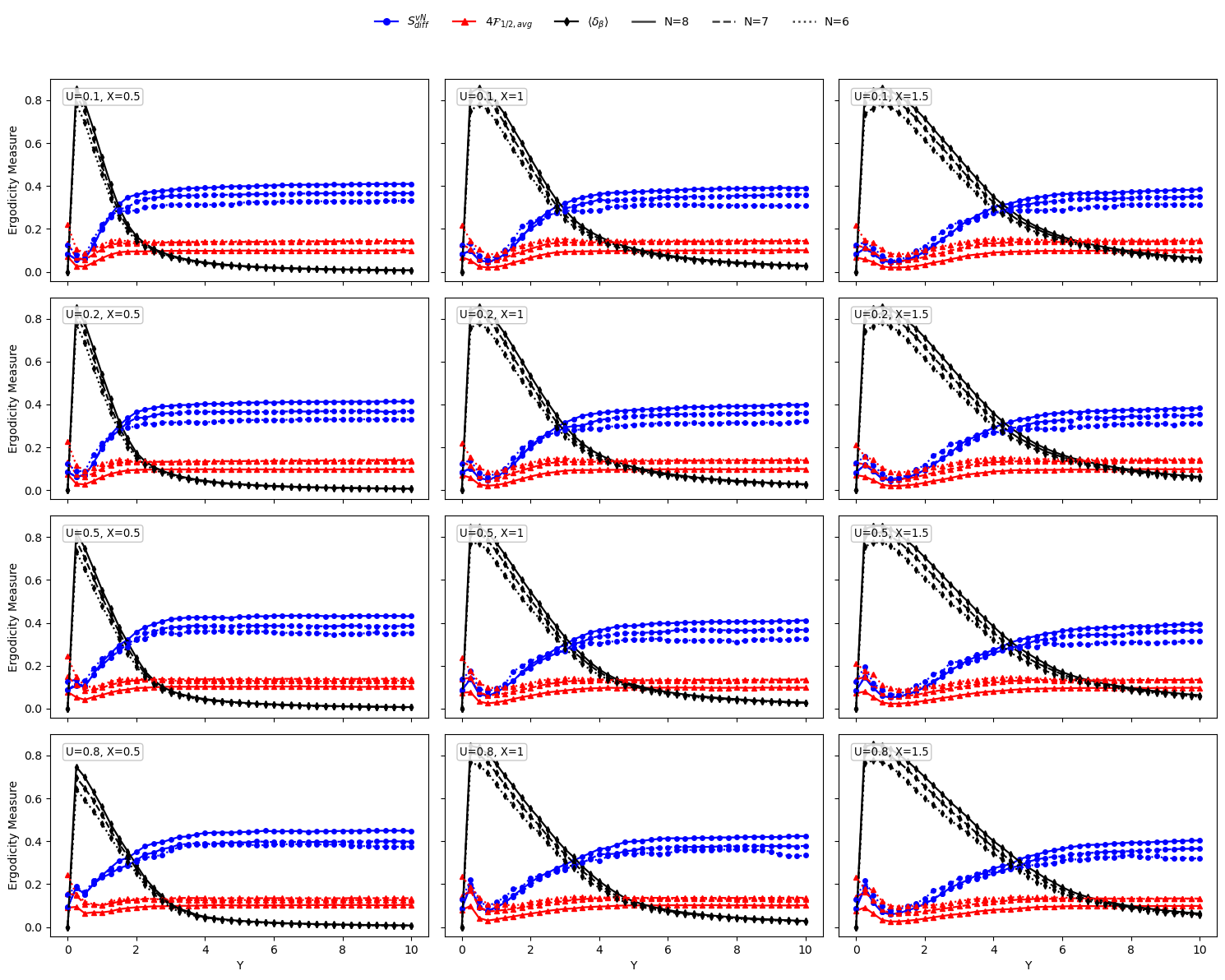}
    \caption{Comparison of probability leakage, Page value deficit, and average antiflatness as $Y$  increases for multiple different parameter sets and different system sizes.   Each ergodicity measure is denoted by different color and marker shape and the system size is denoted by line style.  }
    \label{fig:all}
\end{figure*}

In Figure \ref{fig:all}, we compare behavior of the CAHM's probability leakage, the entanglement dome's deficit with the Page value, and the average antiflatness at different system sizes and different parameter values for $U$ and $X$.  Changing $U$ has relatively no effect to the behavior of our three measured quantities. Changing $X$ introduces more differences in the plots, the larger the $X$ value, the more the valley or peaks broaden in the varied $Y$-parameter.  Additionally, changing system size has also very little effect on these plots.  Overall, all these changes still reveals ergodic like behavior in the same regions, regardless of system size or non-coupling parameter changes.

\end{appendix}

\end{document}